\documentclass{pas}

\newtheorem{lemma}{Lemma}
\usepackage{multirow}
\usepackage{siunitx}
\usepackage{amsmath}
\usepackage{amsfonts}

\usepackage{comment}
\usepackage{enumitem}

  \usepackage{tikz}
  \usetikzlibrary{arrows.meta, positioning, fit, backgrounds, calc}
  \usepackage{xcolor}
  \usepackage[T1]{fontenc}
  \usepackage{lmodern}
\usepackage{tcolorbox}

  \definecolor{cHost}  {HTML}{CCCCCC}   
  \definecolor{cCuda}  {HTML}{AED6F1}   
  \definecolor{cCuTen} {HTML}{A9DFBF}   
  \definecolor{cTCC}   {HTML}{FAD7A0}   
  \definecolor{cSolve} {HTML}{D7BDE2}   
  \definecolor{cCCG}   {HTML}{A8E6CF}   
  \definecolor{cFFT}   {HTML}{FDEBD0}   
  \definecolor{cOut}   {HTML}{D5F5E3}   

  \tikzset{
    >=Stealth,
    arr/.style   = {->, thick, shorten >=1pt, shorten <=1pt},
    conn/.style  = {dashed, draw=gray!55, shorten >=3pt, shorten <=3pt},
    mbox/.style  = {
      draw=black, thick, rounded corners=4pt,
      minimum width=78mm, text width=76mm,
      align=center, inner sep=6pt, font=\sffamily\small
    },
    pbox/.style  = {
      draw=black, thick, rounded corners=3pt,
      minimum width=66mm, text width=64mm,
      align=left, inner sep=5pt, font=\sffamily\small
    },
    lbox/.style  = {
      draw=black, rounded corners=3pt,
      minimum width=28mm, text width=26mm,
      align=center, inner sep=4pt,
      font=\sffamily\footnotesize
    },
    wbox/.style  = {
      draw=black, thick, rounded corners=4pt, fill=cOut,
      minimum width=23mm, text width=21mm,
      minimum height=22mm, align=center,
      inner sep=4pt, font=\sffamily\footnotesize
    }
  }
\DeclareRobustCommand{\orcid}[1][]{\href{https://orcid.org/#1}{\raisebox{-0.15ex}{\includegraphics[height=1.7ex]{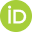}}}}

\usepackage{booktabs}
\begin{document}

\lefttitle{Publications of the Astronomical Society of Australia}
\righttitle{J. Smallwood}

\jnlPage{1}{4}
\jnlDoiYr{2021}
\doival{10.1017/pasa.xxxx.xx}

\articletitt{Research Paper}

\title{Protecting astronomical sources during adaptive spatial filtering for radio frequency interference mitigation with the LAMBDA dipole array}

\author{\sn{Smallwood} \gn{J.}$^{1,2}$\protect\orcid[0009-0006-4111-7610],
        \sn{Deller} \gn{A.}$^{1,3}$,
        \sn{Jameson} \gn{A.}$^{3}$,
        \sn{Phillips} \gn{C.}$^{2}$,
        \sn{Cook} \gn{J.}$^{4}$ and
      \sn{Vernstrom} \gn{T.}$^{4}$}

\affil{$^1$Centre for Astrophysics and Supercomputing, Swinburne University, VIC 3122, Australia;\\
       $^{2}$CSIRO, Space and Astronomy, P.O. Box 76, Epping, NSW 1710, Australia;\\
       $^{3}$Fourier Space, Swinburne University, Hawthorn, VIC 3122, Australia;\\
   		$^{4}$CSIRO, Space and Astronomy, Kensington, WA 6151, Australia.}

\corresp{J. Smallwood, Email: jsmallwood@swin.edu.au}

\citeauth{Smallwood et al., Protecting astronomical sources during adaptive spatial filtering for radio frequency interference mitigation with the LAMBDA dipole array. {\it Publications of the Astronomical Society of Australia} {\bf 00}, 1--12. https://doi.org/10.1017/pasa.xxxx.xx}

\history{(Received xx xx xxxx; revised xx xx xxxx; accepted xx xx xxxx)}

\begin{abstract}
Given the rapid growth in the number of possible interferers, radio astronomy requires new techniques beyond flagging and excision for reducing the impact of radio frequency interference (RFI).
  Spatial filtering is a technique that utilises eigenmodes of the visibility matrix to suppress RFI, but unconstrained removal of eigenmodes may also erase desired astronomical signals. 
  In this paper we present a novel framework for protecting known astronomical structures during adaptive spatial filtering. Unresolved sources are
preserved by restricting the nulled subspace to the orthogonal complement of their spatial signatures, while resolved structure is protected by subtracting model visibilities before
filtering and restoring them afterwards. We demonstrate these methods using commissioning observations from the Low-frequency Australian Megametre-Baseline
Demonstrator Array (LAMBDA), mitigating RFI from an Orbcomm satellite.
Protection substantially improves recovery of the underlying sky; nulling two eigenmodes suppresses the satellite by approximately 20~dB (two orders of magnitude), and the resulting image is consistent with an image of a nearby RFI-free channel. Substituting a deliberately falsified sky model shows that an incorrect model can imprint on the resulting image at high numbers of nulled eigenmodes, irreversibly degrading the data. 
These results establish a practical framework for suppressing strong RFI while retaining astronomical structures, and delineate the regime in which it can be trusted.
\end{abstract}


\maketitle

\section{Introduction}\label{sec:intro}
Radio frequency interference (RFI) is a long-standing problem in radio astronomy.
Interferers are plentiful and include transmission towers for radio and
television, cellular towers, satellites, and communications from aircraft.
These interfering signals are often many orders of magnitude stronger than the
cosmic signals of interest.
Astronomers have few options to combat the threat of RFI contamination
\citep{an_radio_2017, baan_rfi_2011}: 

\begin{enumerate}[topsep=1pt]
  \item \textbf{Prevention:} Use of protected spectrum bands, radio quiet zones,
    shielding of radio equipment, and collaboration with satellite companies to reduce
    their impact. 

\item \textbf{Excision:} Flagging RFI-affected data and removing
  it from analysis, along with any underlying signal. 

\item \textbf{Subtraction:} Techniques to remove RFI while
  preserving the underlying signal.
\end{enumerate}

Significant attention has been paid to options 1 and 2.
For example, \cite{nhan_toward_2024} and \cite{nhan_ods_2025} show the effectiveness of
working with satellite companies to mitigate the effect of satellites on
radio telescope operations. Additionally, many telescopes use software such as
\texttt{AOFlagger} \citep{offringa_interference_2023} to excise
RFI-affected data in post-processing.

Prevention and excision methods will become less effective as the radio spectrum becomes more crowded and the use of non-geostationary satellites increases.
The number of satellites in orbit has more than
quintupled from $\num{3371}$ in 2020 to $\num{18840}$ in 2026
\citep{satellite_industry_association_historic_2025,esa_space_2026}. This has been driven
by increased use of satellites for delivering internet and telecommunications
services, especially to rural areas, where radio telescopes are often located. Even defunct satellites that are
no longer actively transmitting can interfere: \cite{james_nanosecond-duration_2025} report a short, powerful
burst from the Relay-2 satellite captured by the Australian Square Kilometre Array Pathfinder (ASKAP; \citealp{hotan_australian_2021}).
Increasing numbers of interferers will eventually overwhelm excision-based
methods, as the fraction of the spectrum that remains `pristine' approaches zero. Development of methods
to recover signal beneath the interference is essential.

In this paper, we utilise adaptive eigenmode-based spatial filtering to see through interference to the underlying cosmic signal.
In particular, we focus on dense antenna arrays, including both
phased array feeds (PAFs) and aperture arrays.
RFI mitigation is particularly important for aperture arrays as they see the
whole sky at once, increasing the number of interferers that enter through the sidelobes of the antenna.
While the results in this paper are demonstrated using a low-frequency aperture array, the same
principles apply to PAFs, such as the new cryogenically cooled phased array feed receiver (cryoPAF) on the
Murriyang telescope \citep{dunning_wideband_2023}. 

A persistent concern with spatial filtering is that astrophysical signals of interest will be removed along with the interference \citep[see, for example, Sections~2.2 and 4 of][]{kocz_radio_2010}.
Strong sources like the Sun are particularly at risk.
Because corrections made by such adaptive methods cannot be undone, the risk is acute in schemes that null
a constant number of eigenmodes in every time period, since the number of interfering signals may fluctuate.
This concern must be addressed for such methods to earn the trust of the astronomical community.

Here we present a framework utilising a pair of methods for protecting astronomical structures whilst removing RFI using adaptive eigenmode-based spatial filtering:
the first method protects unresolved point sources (Section~\ref{sec:point-source}), and the second protects extended astronomical structures (Section~\ref{sec:extended-emm}).
We apply both methods together to null a low-Earth-orbit (LEO) Orbcomm satellite while protecting the Sun and the Galactic plane (Section~\ref{sec:orbcomm-results}).
To build the foundation for this result, we present an overview of spatial filtering (Section~\ref{sec:spatial-filtering}) and introduce the Low-frequency Australian Megametre-Baseline Demonstrator Array (LAMBDA) (Section~\ref{sec:lambda}).

\section{Spatial Filtering Overview}\label{sec:spatial-filtering}

The wavefront of a signal arriving at an antenna array passes some antennas before others, depending on its direction of propagation.
This causes a characteristic delay pattern known as a \textit{spatial signature}.
\textit{Spatial filtering} uses this spatial
signature to combine the antenna outputs so as to enhance signals arriving from some directions and diminish those from others.

Directions of diminished gain are referred to as \textit{nulls}.
Fixed, or static, nulls can be utilised where the spatial signature of a stationary interfering signal is known beforehand, such as that of a frequency-modulated (FM) radio station relative to an aperture array.
Placing nulls for unknown interferers, especially moving ones, requires more effort. The spatial signature must be estimated periodically, and the nulls must move to track the interferer's motion.
We refer to this as \textit{adaptive} spatial filtering, as opposed to \textit{fixed}.
Whether adaptive or fixed, spatial filtering can be applied both to beamforming (the weighting and summing of electric fields) and to imaging (the Fourier transform of cross-correlated electric fields).
More information on the formation of \textit{beams}, by beamforming, and \textit{visibilities}, by correlation, will be given in Section~\ref{sec:beamforming}.

Spatial filtering is a mature theory with applications across many
fields, including meteorology, defence, and wireless
communications. It has a long history within radio astronomy, beginning with \cite{leshem_multichannel_2000},
\cite{boonstra_spatial_2002}, \cite{raza_spatial_2002}, and
\cite{van_der_veen_signal_2004}, who applied spatial filtering techniques to the Westerbork Synthesis Radio Telescope.
\cite{kocz_radio_2010, kocz_enhanced_2012}
 filtered the thirteen beams of the multibeam receiver on the Murriyang telescope at Parkes, leading to related methods being applied to the multibeam receiver at the Five-hundred-meter Aperture Spherical Telescope (FAST) \citep{bai_radio_2025}.
Similar techniques have been applied to phased arrays. \cite{chippendale_interference_2017} used a modified ASKAP PAF on Murriyang, while
\cite{ruzindana_real-time_2021} and \cite{whipple_wideband_2023} contributed to
a pipeline for the Advanced L-band
Phased Array Camera for Astronomy (ALPACA) using single-eigenmode subspace projection.
\cite{andrew_spatial_2026} also recently applied spatial filtering techniques to improve the signal-to-noise ratio of fast radio bursts detected with the Canadian Hydrogen Intensity Mapping Experiment (CHIME).

Many of the above works apply spatial filtering to beams or visibilities output from the telescope.
This is an attractive approach as filtering is then
applied offline and can be used on archived data, and few, if any, changes are required
to the production data-processing pipeline. The changes are also reversible.
The drawbacks are threefold: strong RFI can exceed the representable range of the archived data format, causing clipping or overflow and thereby corrupting the data; in the case of beams, the spatial, and often phase, resolution of the per-antenna datastreams is lost;
and visibilities must have sufficiently fine time resolution to avoid smearing moving interferers (see Section~\ref{sec:smearing}).

Applying spatial filtering in real time is more challenging, but more powerful.
Operating directly on the complex voltage data at a per-antenna level preserves the spatial information, which can then be used to locate and target interferers.
The challenge is that saving per-antenna voltages is impractical at the data rates involved, so adjustments must be made online and therefore cannot be undone.
The finality of these corrections makes careful design of the filter's implementation critical.

To the authors' knowledge, only one production telescope system currently uses
spatial filtering: ASKAP applies a static null to mitigate RFI from
a field-programmable gate array (FPGA) clock \citep{lourenco_mitigation_2024}.
\subsection{Beamforming, Imaging, and Subspace Projection}\label{sec:beamforming}

Given input complex voltage data from $N$ antenna datastreams, each with $T$ time samples, denoted as $X\in \mathbb{C}^{N\times T}$, astronomy pipelines can form many different science products. 
We will focus on two such products, \textit{visibilities} and \textit{beams}, and detail how spatial filtering can be performed with each. 

\subsubsection{Visibilities and Imaging}
Visibilities are the correlations of the electric fields sensed at pairs of antennas separated by some distance, and are assembled into the visibility matrix.
In practice, the `FX' correlator is the most commonly used method of forming visibilities.
In such a correlator, visibilities are formed by first taking the Fourier transform (F) of the antenna datastreams to produce coarse channels, and then, for each coarse channel, cross-correlating (X) each pair of antenna datastreams by multiplying one datastream element-wise by the complex conjugate of the other and then integrating.
The visibility matrix for a coarse channel is expressed mathematically as \mbox{$R=XX^{*}$}, where $^*$ denotes the conjugate-transpose operation.
Images are then formed by taking the Fourier transform of the visibilities, a consequence of the van Cittert--Zernike theorem \citep[see Chapter~15 of][]{thompson_interferometry_2017}.

Spatial filtering of visibilities is derived from the following generally accepted model.
We begin from Maxwell's assertion that electric fields are linear, and thus the voltage at
an antenna is the sum of all signals arriving at the antenna, weighted by
the gain in the direction of origin.
We decompose the visibility matrix $R$ into the sum of visibilities from three contributions:
the cosmic signals of interest $R_{v}$; $n$ interferers, each with spatial signature $a_{i}$ and power $\sigma^{2}_{s,i}$; and independent thermal noise with power $\sigma^{2}$ at
each antenna:
\begin{equation}
  R = \sum_{i=0}^{n-1}\sigma^{2}_{s,i} a_{i} a_{i}^{*} + R_{v} + \sigma^{2}I,
  \label{eq:model}
\end{equation}
where $I$ is the identity matrix. 
The thermal noise power $\sigma^{2}$ will also be referred to as the \textit{noise level} or \textit{noise floor}.
The assumption of independent noise between the antennas may be violated in dense arrays like PAFs and aperture arrays, for example, in the case of mutual coupling, where nearby antennas experience electromagnetic interaction leading to correlated noise \citep[see][]{ohara_uncovering_2025,di_ninni_mutual_2022,borg_-sky_2020,landon_phased_2010}.
In that case, $\sigma^{2}I$ can be replaced with an estimated noise correlation matrix $R_{n}$ that is not diagonal.
In this work, we assume independent receiver noise between antennas, leaving the treatment of correlated noise to future work.

This decomposition of Equation~\ref{eq:model} assumes that the cosmic signals, interferers, and thermal noise are mutually uncorrelated, so the cross terms vanish in expectation; finite-sample estimates may still retain non-zero cross terms. It also assumes that the signal chain remains linear, even in the presence of strong RFI; in practice, this is not always the case and depends on the hardware and the type of interferer. 
Saturation of the receiver or analogue-to-digital converter (ADC) introduces non-linear distortion that downstream spatial filtering cannot generally reverse.
We therefore assume an unsaturated receiver system. Classically, it is also assumed that the power of the interferer is much greater than that of the cosmic signals and thermal noise ($\sigma^{2}_{s} \gg \sigma^{2}$), and so the contribution of $R_{v}$ to the visibilities, and hence to the eigendecomposition of $R$, is negligible.
In practice, these assumptions do not hold consistently, as we explore in Section~\ref{sec:orbcomm-observations}.

Nevertheless, under the assumptions above, the eigendecomposition $R=U\Lambda U^{*}$ is separated into two orthogonal subspaces: the \textit{signal subspace} $U_{s}$, a collection of eigenmodes associated with interfering signals; and the \textit{noise subspace} $U_{n}$, eigenmodes associated with the cosmic signals and thermal noise.
To highlight that an astronomical signal may be flagged as part of the signal subspace, we deliberately use the term \textit{signal subspace} rather than the common \textit{interference subspace} throughout this paper.
We refer to the subspace $A$ chosen to be nulled as the \textit{nulled subspace}; generally, this will be $U_{s}$ with corrections made to protect astronomical signal (see Section~\ref{sec:astro-structure}). 

Once a nulled subspace $A$ is chosen (and therefore $A_{\perp}$ retained), the orthogonal projection matrix is formed
\begin{equation}
P_{\perp}= A_{\perp}A_{\perp}^{*} = I - A A^{*},
\end{equation}
and the filter is applied to the visibilities to form the corrected visibilities
\begin{equation}
	\tilde{R} \mathrel{:=} P_{\perp} R P_{\perp}.
	\label{eq:vis-null}
\end{equation}

The orthogonal projector is only one possible filter; others include the oblique projector of \cite{hellbourg_oblique_2012}, which projects into the noise subspace at an angle specified by a physical direction of interest.
For simplicity, we use the orthogonal projector in this work.

As another alternative to Equation~\ref{eq:vis-null}, in the case where $U_{s}$ of rank $n$ is to be nulled, the first $n$ eigenvalues of the visibility matrix can be explicitly zeroed before the visibilities are reconstructed and imaged.
Mathematically, let $\Lambda$ be the diagonal matrix of eigenvalues of $R$ and $U$ the matrix of eigenvectors, and let $\tilde{\Lambda}$ be a copy of $\Lambda$ with the desired eigenvalues set to zero.
The corrected visibilities are then given by 
\begin{equation}
	\tilde{R} = U \tilde{\Lambda} U^{*}.
	\label{eq:reconstruction}
\end{equation}

As a less destructive alternative to eigenvalue nulling, \cite{kocz_radio_2010} suggested eigenvalue shrinking. 
Indeed, in some situations it is preferable to shrink rather than null sources like the Sun, since nulling may leave a large negative bowl at its position and at the positions of its sidelobes.
Rather than being zeroed, the eigenvalue is shrunk to an estimate of the noise level $\sigma^{2}$, and the corrected visibilities are reconstructed as in Equation~\ref{eq:reconstruction}.
This has theoretical support, as an eigenvalue associated with a signal that is mutually uncorrelated with the other signals has a power of $\sigma^{2}_{s,i} + \sigma^{2}$, and so zeroing the eigenvalue over-subtracts the signal. 
Estimates of the noise level are usually taken as the average of the eigenvalues in the estimated noise subspace, but if the number of antennas is much larger than the expected number of interfering signals, the median can also serve as an estimate.

These corrections complicate the process of forming unbiased images. 
When corrected visibilities are integrated, for example where corrections are applied at a short timescale before being averaged for output, the corrections themselves introduce a bias into the result.
Section~VI.D of \cite{leshem_radio-astronomical_2000} presents a correction for this in the case of simple averaging.
Effects on the image are largest in areas highly correlated with the removed spatial signatures. 

\subsubsection{Beamforming}
Beamforming is the process of linearly combining the antenna datastreams into a beam. 
Rather than forming visibilities via voltage cross-correlation, which can be transformed into an image with many pixels, beamforming weights and sums voltages to form a time series with certain features, for example, maximal gain in a single direction.
This summation preserves phase information initially, although it is often followed by square-law detection and integration to measure power (just like forming a single pixel of an image), and it generally facilitates analysis at higher time resolution than is performed in the imaging domain.
However, it is also possible to form multiple beams (effectively, multiple pixels) simultaneously.
Mathematically, an ensemble of beams is described by beam weights $w \in \mathbb{C}^{N\times B}$, where $B$ is the number of desired beams.
The resulting output beam matrix, $y \in \mathbb{C}^{B\times T}$, is given by
\begin{equation}
y = w^{*} X.
\end{equation}

Spatial filtering in beamforming removes RFI power from a beam
by updating its beamforming weights to reduce sensitivity in the direction of an interferer.
It is common to project the weights into a subspace orthogonal to the interferer using a projection matrix, or \textit{filter}.
Given a filter $P_{\perp} \in \mathbb{C}^{N\times N}$, the updated weights $w_{c}$ are calculated as
\begin{equation}
w_{c} = P_{\perp}^{*} w,
\label{eq:weight-update}
\end{equation}
resulting in the corrected beams
\begin{equation}
y_{c} = w_{c}^{*} X = w^{*} P_{\perp} X.
\label{eq:weight-update-2}
\end{equation}
The corrected beams have nulls in the directions described by the nulled subspace $A$.

\subsection{Subspace Smearing and the Choice of Integration Time}\label{sec:smearing}
An integration time must be chosen when an interferometer outputs visibilities. 
Several factors govern this choice, including the output data rate for writing to disk and the specific science requirements.
Using eigenmode-based spatial filtering imposes a further constraint. 
An interferer will usually contaminate a single eigenmode; however, if it moves sufficiently through physical space during an integration, its contamination is \textit{smeared} across several. 
Mitigating a smeared interferer requires nulling more eigenmodes, each carrying the risk of destroying the desired astronomical signal. 
The integration time must therefore be short enough to keep this smearing small.

The cadence of weight updates (for beamforming) or visibility output (for imaging) is critical for avoiding smearing.
A fast cadence may create practical issues, such as storage space and bandwidth, for higher-frequency arrays.
In these cases, mitigation needs to be undertaken on-chip in an automated approach, correcting visibilities on a shorter timescale before integrating them for output.

Smearing is a function of integration time, frequency, and maximum baseline length. Shorter baselines, lower frequencies, and shorter integration times will all reduce smearing.
As an illustrative example, Table~\ref{tab:smearing_tmax} shows the time taken for a LEO interferer to accumulate a fringe-phase drift of $\Delta\phi_{\mathrm{max}}=0.1$ rad, for a range of maximum baselines at both 137.5~MHz and 1400~MHz.

\begin{table}
\caption{Maximum integration time $T_{\mathrm{max}}$ before a LEO
	interferer has a fringe-phase drift of
	$\Delta\phi_{\mathrm{max}}=0.1$ rad across the integration. This is a function of the longest
	baseline in the array and the observing frequency. The angular rate of the interferer is assumed to be that at zenith, $\dot{\theta}=0.53$
	deg\,s$^{-1}$, for a circular orbit at 800~km. This is intended to highlight the differences in coherence time across baseline and frequency, and $T_{\mathrm{max}}$ should not be interpreted as a target for avoiding smearing.}	\label{tab:smearing_tmax}

	\centering
	\begin{tabular}{rrr}
		\toprule
		& \multicolumn{2}{c}{$T_{\mathrm{max}}$ (ms)} \\
		\cmidrule(lr){2-3}
		$b_{\mathrm{max}}$ (m) & 137.5~MHz & 1400~MHz\\
		\midrule
		1 & \num{3723} & 366 \\
		10 & 372 & 37 \\
		100 & 37 & 4 \\
		\num{1000} & 4 & 0.4 \\
		\bottomrule
	\end{tabular}
	
\end{table}

\section{Description of LAMBDA}\label{sec:lambda}
Data for this paper was captured during the ongoing commissioning of the Low-frequency Australian Megametre-Baseline Demonstrator Array (LAMBDA)\footnote{\url{https://www.atnf.csiro.au/projects/instrumentation/lambda/}}. LAMBDA will be described in full in an upcoming paper (Roberts et al., in prep.). A short overview of the current system is presented here to aid understanding of this paper.

LAMBDA is a low-frequency array operating from \mbox{50--350~MHz}, with the goal of adding Very Long Baseline Interferometry (VLBI) capabilities for the Southern Hemisphere, with a particular focus on forming baselines with the low-frequency portion of the Square Kilometre Array (SKA-Low).
LAMBDA is envisaged to consist of 4--6 stations, each comprising 256 SKA Log-periodic Antenna (SKALA) 4.2 elements \citep{de_lera_acedo_skala_2015}, across Australia and international partner sites.
At the time of submission, a prototype array of 36 antennas is operational as a test system at the Paul Wild Observatory near Narrabri, New South Wales, Australia, with plans to scale to 256 antennas in the future. 
A second site of 36 antennas is under construction at Parkes, New South Wales, Australia.

\begin{figure}
	\centering
	\includegraphics[width=\columnwidth]{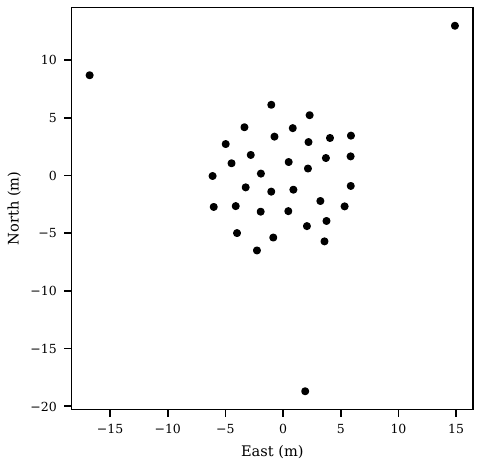}
	\caption{The layout of the 36 antennas at the LAMBDA site in Narrabri. The maximum baseline is 34.24~m and the minimum baseline is 1.74~m. All antennas are on a mesh grid and have negligible vertical components.}
	\label{lambda-36-layout}
\end{figure}

The 36 antennas at Narrabri are laid out in a dense core of 33 antennas with three outrigger antennas, shown in Figure~\ref{lambda-36-layout}.
The antenna positions are sampled from the layout of an SKA-Low station aligned to local north.
Voltages are digitised and routed to four Xilinx Alveo U45N FPGAs for coarse channelisation using a polyphase filterbank. 
Coarse channel centres are 781.25~kHz apart, with the bandwidth oversampled by a factor of $\frac{32}{27}$ for a recorded coarse-channel bandwidth of
925.93~kHz. The channelised voltages are packetised and sent over 100-gigabit Ethernet to the processing server.

The processing server has four Mellanox network interface cards, each receiving one group of ten antennas with two polarisations, with one group having four null channels.
The data rate is approximately 38.4~MB per second per coarse channel per 10 antennas; example data volumes per second are given in Table~\ref{data-flows-lambda}.
The server contains one NVIDIA RTX 4000 Ada Generation graphics processing unit (GPU) for data processing. 
Beamforming and correlation are performed using a bespoke GPU-accelerated signal-processing pipeline, to be described in detail in an upcoming paper (Smallwood et al., in prep.).
The current processing requirements are modest due to the small number of elements, making LAMBDA an excellent testbed for flexible implementations of spatial filtering, and for identifying other promising approaches to real-time RFI mitigation.

\begin{table}[b!]
 \caption{Data flows per second for different LAMBDA configurations.}\label{data-flows-lambda}
 \centering
 {\tablefont\begin{tabular}{@{\extracolsep{\fill}}rrr}
   \toprule
    \# Antennas& \# Channels&
     Data Rate (GB/s) \\
     \midrule
    36 &         8&  1.2\\
    36 &         24&  3.7\\
    36 &         80&  12.3\\
    256 &         8&  8.0\\
    256 &         24&  24.0\\
    256 &         80&  79.9
   \botrule
    \end{tabular}}
\end{table}

\subsection{Data Calibration}\label{sec:calibration}
For the experimental results in this paper, LAMBDA was first calibrated as follows:
\begin{enumerate}[topsep=1pt]
  \item \textbf{Inter-FPGA delay calibration}: A sample of packets arriving from each
    FPGA was captured and the \mbox{`optimal lag'} to maximise correlation between each FPGA and a reference FPGA
    was computed to align samples between FPGAs to the nearest time sample.
    This assumes that the brightest source is the same across all baselines, which is reasonable given the compactness of the array.
    Once calibrated, this time-sample delay remains constant until an FPGA is rebooted.
  \item \textbf{Antenna gain calibration}: The Sun was used as a calibration source. Observed visibilities were compared to model visibilities over a 90-second period to
    estimate the antenna gains using a non-linear least-squares method.
  \end{enumerate}

This instrument is still in commissioning, and work remains to
improve its calibration accuracy. 
For example, no polarisation calibration has taken place, and there are also subsample delays between antennas from different FPGAs that still require correction.
Any results and visualisations presented in Section~\ref{sec:orbcomm-results} should be interpreted with this in mind; the commissioning data should not be interpreted as demonstrating the final imaging or calibration performance of LAMBDA.

We are now ready to introduce this paper's main contributions and results.

\section{Protecting Astronomical Structures During RFI Mitigation}\label{sec:astro-structure}
Spatial filtering will only be adopted in production environments if there is general trust in the adaptive methods used to mitigate RFI at the telescope.
A concern is that the signal subspace will contain sources of astronomical origin, so that the mitigation filters
both the RFI and the astronomical signal. In that case, there is little benefit over simpler methods such as excision, as the filtered data is irreversibly corrupted and will later have to be discarded.
These concerns are well founded, and it is established that there is leakage between the signal and noise subspaces \citep[see, for example,][]{shaghaghi_subspace_2015}. Additionally, while there should be $n$ bright eigenvalues for $n$ bright signals, each eigenmode does not neatly map to one signal. In practice, the signal subspace rotates so that the brightest eigenmode contains correlated elements of all signals in the signal subspace. 

Disentangling the signal subspace is essential for avoiding unintentional nulling of astronomical signal. In an ideal world, with perfect knowledge of both the array gain and the interfering signals, we would simply subtract the interference from the datastream. In practice, both are imperfectly known. Attempts have been made to estimate interfering signals, such as through reference antennas \citep{jeffs_auxiliary_2005}. These require additional systems to track the interferer and are cumbersome to deploy. We take the opposite approach, using a priori knowledge about the sky to protect astronomical sources during mitigation. 

In this section we explore two methods to protect astronomical signals during adaptive spatial filtering.
The first is intended for unresolved point sources; the second uses sky models to protect higher-rank structures.
Both are applied to protect astrophysical sources while effectively nulling a satellite in real data in Section~\ref{sec:orbcomm-results}.

\subsection{Protecting Unresolved Point Sources}\label{sec:point-source}
As motivation for the protection of unresolved point sources, we use the example of the Sun. During the day, the Sun is usually flagged as part of the estimated signal subspace due to its strength. 
However, we know the direction of the Sun relative to the array, and, as it is unresolved by LAMBDA, we can compute its rank-1 spatial signature.
We can therefore restrict the nulled subspace to the orthogonal complement of the Sun's spatial signature to avoid
nulling this celestial source of interest.

We first carry out a complete QR decomposition \citep[see Sections~6B and 7D of][]{axler_linear_2024} using the Sun's steering vector
to construct the $N$-by-$N$ unitary matrix, where $N$ is the number of retained antenna datastreams, consistent with Section~\ref{sec:beamforming},
\begin{equation}
  Q = \left[\hat{s}\ B\right],
\end{equation}
where $\hat{s} \in \mathbb{C}^{N \times 1}$ is a unit-normalised vector spanning the Sun's spatial signature and $B\in \mathbb{C}^{N\times (N - 1)}$ is an orthonormal basis for its orthogonal complement. Thus,
\begin{equation}
  B^{*}\hat{s} = 0, \qquad B^{*}B = I_{N-1}.
\end{equation}

We then form and eigendecompose the restricted covariance $R_{\perp} = B^{*} R B \in \mathbb{C}^{(N-1)\times (N-1)}$ and collect the eigenvectors associated with its $m$ largest eigenvalues into $V_m$.
These eigenvectors are mapped back into the full antenna space as
\begin{equation}
  A = BV_m, \qquad P_{\perp} = I-AA^{*}.
\end{equation}
Since $A^{*}\hat{s}=0$, the projector satisfies $P_{\perp}\hat{s}=\hat{s}$: the nulling operation preserves the solar spatial signature while removing exactly $m$ modes from its orthogonal complement.
This method works best when the interferer is not spatially close to the Sun and the synthesised beam is sufficiently narrow to distinguish the source and interferer. 
In general, a narrower synthesised beam improves discrimination, including when a sufficiently bright interferer enters through the sidelobes of the synthesised beam.
We note that the nulled subspace obtained through this technique will be different from that obtained by selecting the brightest eigenvectors of the full covariance and subsequently projecting them into the orthogonal complement of the Sun's spatial signature.

In the implementation below, this construction is applied to the diagonally normalised covariance\footnote{Diagonal normalisation gives $C$ unit diagonal but does not remove correlations between antenna noise contributions.} $C=D^{-1}RD^{-1}$, where $D=\operatorname{diag}(\sqrt{R_{11}},\ldots,\sqrt{R_{NN}})$ and $R$ is the covariance entering the nulling stage.
The protected steering vector is transformed by the same $D^{-1}$ before unit normalisation and QR decomposition.

Protection of multiple unresolved point sources is possible by including their spatial signatures in the QR decomposition.
For $k$ linearly independent protected signatures, the orthogonal complement has dimension $N-k$. The covariance restricted to this space is then eigendecomposed as above.

In practice, bright unresolved sources can be identified in a sky model and their spatial signatures included in the protected basis before estimating the nulled subspace.

While this method works well for a small set of unresolved point sources, extended emission may be of higher rank. We look next at a method for protecting extended structures by subtracting a sky model from the observed visibilities prior to spatial filtering.

\subsection{Removing Astronomical Signals Before Mitigation}\label{sec:extended-emm}
The second way to protect astronomical objects is to subtract a model of the sky in the field of view from the observed visibilities.
At each time step, the sky model is computed, converted into visibilities, and subtracted from the observed visibilities, subject to the constraint that the resulting matrix
remain positive semi-definite. 
This model will not be perfect, and the sky will vary intrinsically due to factors such as ionospheric scintillation; however, differences between the model and reality will be small so long as a reasonably correct model is used and the telescope is well calibrated.
Any such difference between reality and the model is restored when the model visibilities are added back, provided it is not filtered away. 
As long as the astronomical source {\em residuals} are small compared to the interference (as opposed to the classical requirement that the astronomical source {\em itself} is small compared to the interference), they will not be absorbed into the brightest eigenmodes.

Mathematically, if $R_{t}$ is the observed visibility matrix at time $t$ and $M_{t}$ the model, then 
\begin{equation}
Q_{t} = R_{t} - \phi_{t} M_{t}
\end{equation} 
is computed, where $0 \le \phi_{t} \le 1$ is a cap to avoid $Q_{t}$ becoming non-positive semi-definite. We refer to $\phi_{t}$ as the \textit{positive semi-definite cap} (\textit{PSD cap}) throughout the rest of this paper, and its mathematical details can be found in Appendix~A. RFI mitigation is then carried out on $Q_{t}$, and the removed structure added back to the corrected visibilities $\tilde{Q}_{t}$ prior to integration and output
\begin{equation}
\tilde{R}_{t} = \tilde{Q}_{t} + \phi_{t} M_{t}.
\end{equation}
Provided the array calibration is good enough to make the subtraction accurate, this prevents the modelled structures from
being removed during RFI mitigation, as they are no longer present in the matrix $Q_{t}$ on which the mitigation acts.

This method differs from differencing-based sky subtraction \citep{wilensky_absolving_2019}, where visibilities are differenced to remove slowly varying sky structures. Sky subtraction requires that the RFI be rapidly varying and fails for omnipresent RFI such as that from FM radio stations.

For the purposes of our application with LAMBDA in the next section, we use the Haslam sky map as our model \citep{remazeilles_improved_2015}.
We scale the map from 408~MHz to 137.5~MHz using an assumed spectral index of $-2.55$, and then multiply it by the average SKA-Low element beam pattern from the \texttt{ska-ost-low-uv}\footnote{\url{https://gitlab.com/ska-telescope/ost/ska-ost-low-uv}} package to account for the estimated LAMBDA primary beam response. This is discrete-Fourier-transformed to create the model visibilities. We will refer to the visibilities derived from this procedure, and to the corresponding dirty image, as the \textit{template visibilities} and \textit{template image}, respectively.

The description has so far considered a single polarisation product.
In principle, both methods for signal preservation can be extended to full-Stokes observations by protecting both polarisation responses and consistently treating all polarisation correlation products, including cross-hand correlations.
This requires accurate polarisation responses and calibration, and for that reason is beyond the scope of this paper (see Section~\ref{sec:calibration}).

\section{Application to Mitigating an Orbcomm Satellite}\label{sec:orbcomm-results}
As discussed in Section~\ref{sec:intro}, satellites are an increasing threat to radio telescopes, and LEO
satellites represent some of the fastest-moving RFI. As noted in Section~\ref{sec:smearing}, LAMBDA's low observing frequency and short baselines place us in some of the
most favourable conditions for nulling such objects, owing to the large beam size and consequently slower smearing rate.

\subsection{Observations and Data Selection}\label{sec:orbcomm-observations}
Orbcomm satellites transmit at approximately 137.5~MHz. Data was taken on 2026-06-11 from 15:11--15:30 local time (05:11--05:30 UTC) before, during, and after a pass of the ORBCOMM FM117 satellite. Eight consecutive coarse channels were captured and visibilities were dumped to disk at 17.7~ms time resolution. Two of these channels were selected for analysis, one containing the RFI emission from the satellite (the \textit{affected channel}, centre frequency 137.5~MHz), and one that was free of interference (the \textit{clean channel}, centre frequency 134.375~MHz). 
The other six channels were relatively clean; however, several contained bursts of impulsive RFI. The clean channel was relatively unaffected across the entire observation.
Data from the X and Y polarisations was averaged to form a Stokes I measurement. Visibilities were captured from LAMBDA; all subsequent analysis was performed offline.

LAMBDA was calibrated earlier in the day during a period with no satellites present in the affected channel, near the Sun's maximum elevation.
Seven antennas were flagged during calibration and their datastreams zeroed, so the following results use 29 of the 36 antennas.
Of these seven, one antenna had an experimental low-noise amplifier (LNA) that had a much lower gain than the others.
The remaining six were flagged due to unstable phases or amplitudes in one or both polarisations during the calibration observation.

To show the satellite's motion, dirty images were formed by taking a discrete Fourier transform of the visibilities onto a grid containing an orthographic projection of the sky.
The observed motion agrees with the trajectory predicted from the satellite's two-line element set (TLE), obtained from Space-Track\footnote{\url{https://www.space-track.org}}; this predicted trajectory is the ephemeris overlaid on the figures in this section. 
A movie showing this motion can be found in the supplementary materials (Movie~1). 
This TLE was used for visualisation and measurements of apparent brightness along the predicted satellite track (\textit{track brightness}); it was not used to construct the nulled subspace.

Throughout this section we refer to visibilities and dirty images formed by nulling eigenmodes with no protection mechanisms applied as the \textit{unprotected} data, and to visibilities and dirty images formed using the techniques of Section~\ref{sec:astro-structure} as the \textit{protected} data.

Four 120-second time windows with centres spaced 177 seconds apart\footnote{177 seconds corresponds to \num{10000} output visibility time samples.}, henceforth \textit{Windows 1--4}, were chosen for analysis. 
We use Window 2 for the initial point-source protection test, as it is approximately halfway through the satellite's pass and near its maximum elevation. Subsequent comparisons include all four windows.

\begin{figure*}
\centering
\includegraphics[width=\textwidth]{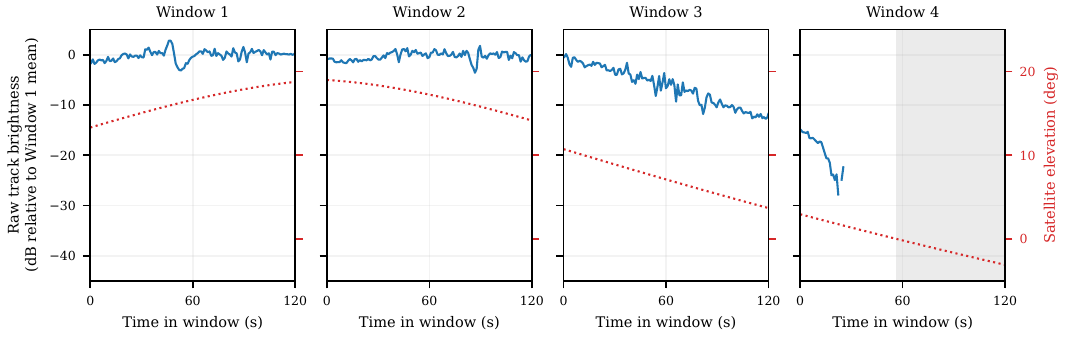}
\caption{Unmitigated brightness along the predicted satellite track (blue, left-hand scale) and satellite elevation (dotted red, right-hand scale) for the four observing windows. Brightness is averaged into approximately one-second bins and expressed in dB relative to the mean brightness in Window 1. Grey shading marks times below the horizon.}
\label{fig:satellite-track-brightness}
\end{figure*}

We quantify the apparent interference level by evaluating the dirty-image brightness at the predicted satellite position in each short integration, before mitigation. Averaged over the above-horizon portions of each window, the brightness values relative to Window 1 are $-0.2$, $-4.9$ and $-22.7$~dB for Windows 2--4, respectively. Figure~\ref{fig:satellite-track-brightness} shows this evolution alongside the satellite elevation. The satellite sets approximately 57 seconds into Window 4, where the measured brightness becomes comparable to noise contributions.

\subsection{Point-Source Protection in Isolation}\label{sec:orbcomm-sun-only}
\begin{figure}
	\centering
	\includegraphics[width=\columnwidth]{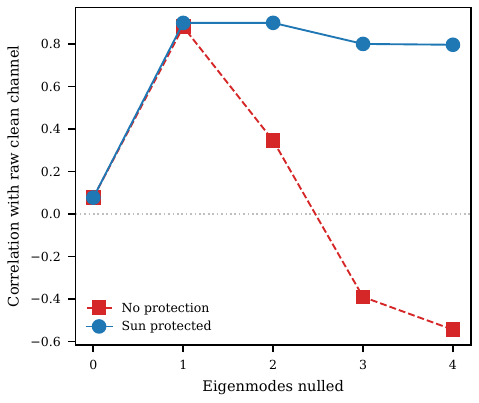}
	\caption{Point-source protection in isolation for Window 2. Image-domain Pearson correlation of the dirty image of the affected channel with the clean channel is shown as a function of the number of eigenmodes nulled at each time step, from zero to four, with the point-source protection of Section~\ref{sec:point-source} applied to the Sun, against a case with no protection. No template visibility subtraction is used here. The protected case outperforms the unprotected case at all non-trivial numbers of nulled eigenmodes.
	}
	\label{fig:point-source-protect-sweep}
\end{figure}

We first show the efficacy of the point-source protection of Section~\ref{sec:point-source} alone.
We conducted a sweep, nulling 0--4 eigenmodes at each time step in Window 2.
For each number of nulled eigenmodes, we computed the pixel-by-pixel image-domain Pearson correlation of the resulting dirty image with that of the clean channel
for two cases: the protected case with the point-source protection applied to the Sun, and an unprotected case. 
As seen in Figure~\ref{fig:point-source-protect-sweep}, the protected case outperforms the unprotected
case at all non-trivial numbers of nulled eigenmodes.
The improvement is initially modest: with one eigenmode nulled, the correlation of the unprotected image with the clean channel is 0.882, as opposed to 0.900 for the protected image. This nevertheless shows that a small amount of the Sun's information has leaked into the brightest eigenmode.
By three nulled eigenmodes, the unprotected image has become anti-correlated with the clean channel, while the protected image retains a correlation of 0.801. The point-source protection is therefore effective in isolation.

\subsection{Protected Subspace Projection}\label{sec:orbcomm-procedure}
Our next experiment employs both protection mechanisms: the point-source protection applied to the Sun, and that of Section~\ref{sec:extended-emm} applied to Galactic-plane structure using the template visibilities.
We use the clean channel to fit the amplitude of the model visibilities to the observed data over a period at the beginning of the observation, before the satellite rises above the horizon.

\begin{figure*}[tb]
  \centering
  \includegraphics[width=\textwidth]{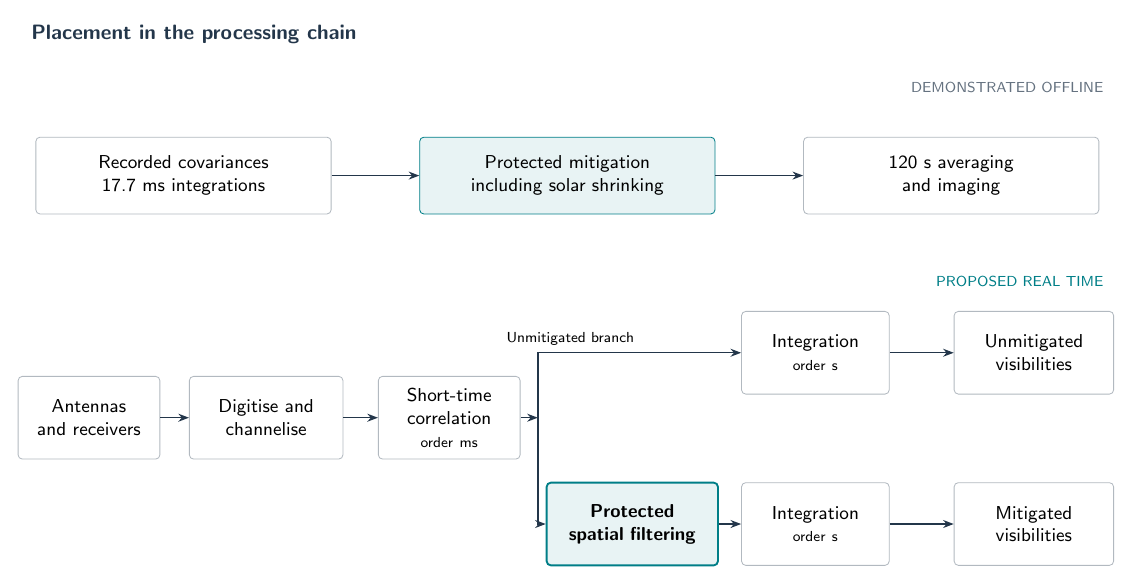}
  \caption{Placement of protected spatial filtering in the LAMBDA processing
  chain. The demonstrated offline analysis (top) applies protected mitigation,
  including solar shrinking, to recorded 17.7~ms covariances before 120~s
  averaging and imaging. In the proposed real-time implementation (bottom),
  short-time covariances are optionally split into unmitigated and protected branches,
  integrated independently, and written as separate visibility streams.
}
  \label{fig:filter-placement}
\end{figure*}

Figure~\ref{fig:filter-placement} shows where protected mitigation enters the processing chain. In this experiment, it is applied offline to each recorded 17.7~ms covariance before longer averaging and imaging. 
A real-time implementation would place the filter between short-time correlation and longer integration. We also show in this figure that the interferometer could output both mitigated and unmitigated integrated visibilities, allowing the efficacy of the spatial filtering compared to traditional post-correlation techniques to be evaluated.

The detailed steps of the proposed technique, henceforth referred to as \textit{protected subspace projection}, are given in Figure~\ref{fig:procedure}.

\begin{figure}[tb]
	\centering
	\begin{tcolorbox}[colback=white, colframe=black, boxrule=0.5pt]
\textbf{Protected Subspace Projection:}
\begin{enumerate}[topsep=1pt,leftmargin=*]
	\item At each time step in the window:
	\begin{enumerate}
		\item The template is subtracted from the visibilities, up to the PSD cap,
		\item The residual covariance is normalised to unit diagonal, and the Sun's steering vector is transformed by the same scaling,
		\item A complete QR decomposition of the transformed steering vector provides a basis for its orthogonal complement, within which the residual covariance is eigendecomposed,
		\item The $x$ brightest eigenmodes in this restricted space are mapped back into the full normalised antenna coordinates and projected out. The filtered covariance is then returned to its original scaling,
		\item The mitigated visibilities' eigenvalues are then shrunk in proportion to the correlation of their eigenvectors with the Sun's spatial signature, so that the array response in the direction of the Sun is close to the estimated noise floor (the median eigenvalue),
		\item The removed PSD-capped template is added back to the mitigated visibilities.
	\end{enumerate}
	\item Visibilities from each time step are integrated and imaged.
\end{enumerate}
\end{tcolorbox}
	\caption{The steps of protected subspace projection, used to mitigate the satellite while protecting the Sun and the Galactic plane. Steps (a)--(f) are applied to each 17.7~ms visibility matrix in the window, and $x$ is the number of eigenmodes nulled.}\label{fig:procedure}
\end{figure}

\begin{figure*}
	\centering
	\includegraphics[width=\textwidth]{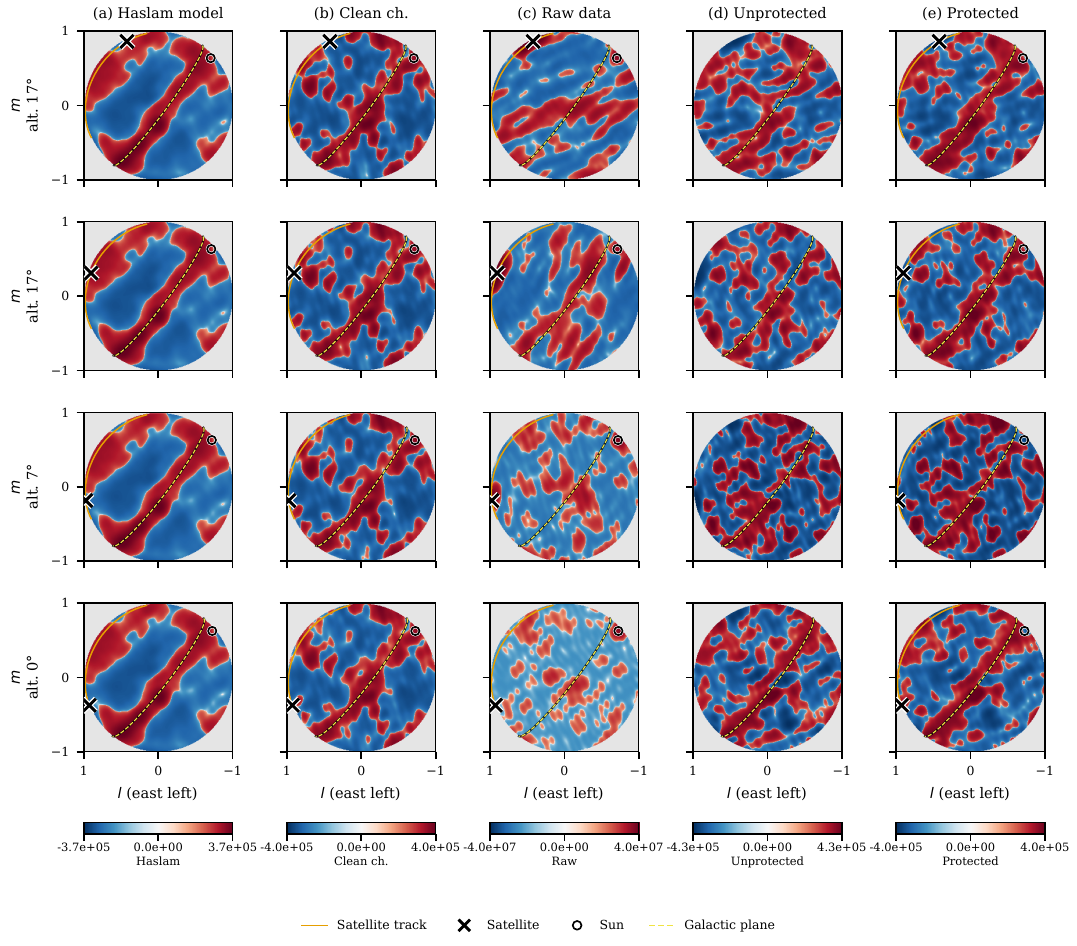}
	\caption{Dirty all-sky images, shown on a signed-log scale for four 120-second windows during the Orbcomm satellite pass. Row $i$ corresponds to Window $i$. In each image, the solid orange line is the satellite ephemeris, with the cross marking the satellite position at the midpoint of the window. The dashed yellow line shows the Galactic plane. `alt' refers to the altitude of the satellite at the midpoint of the observing window. The position of the Sun is marked by the circle in the top right of most panels.
		(a) Dirty template image, corrected for the primary beam response. (b) Dirty image formed from the clean channel with only Sun shrinking applied. (c) Dirty image of the raw visibilities. (d) Dirty image of the unprotected data with two nulled eigenmodes. (e) Dirty image formed using protected subspace projection with two nulled eigenmodes. There are clear morphological similarities among the protected, template, and clean-channel dirty images.
	}
	\label{fig:rfi-comparison}
\end{figure*}

Our target is to recover the morphology of the Galactic plane, which lies hidden in the dirty image beneath two bright sources: the RFI from the satellite and the Sun.
The bright, undeconvolved Sun also produces sidelobes in the dirty images that obscure the diffuse Galactic emission, as visible in row~4, column~(c) of Figure~\ref{fig:rfi-comparison}, motivating the solar eigenvalue-shrinking step. We first protect the Sun during RFI nulling, then shrink its eigenmode contributions towards the estimated noise floor to reduce these sidelobes and reveal the underlying structure (see Section~\ref{sec:beamforming}).

For offline imaging, solar sidelobes could instead be reduced through image deconvolution using CLEAN, subject to sufficiently accurate calibration and modelling of the imaging response. Here, solar eigenvalue shrinking provides a covariance-domain alternative compatible with the proposed real-time processing chain.

We do not apply any bias correction: our method differs substantially from the case derived by \cite{leshem_radio-astronomical_2000}, and applying that correction
would risk biasing the template visibilities, which are not subject to the filter. It is also unclear how to apply the correction in the case of shrunken eigenvalues.
We leave the theoretical derivation of the bias and a possible correction to future work.

\begin{figure*}
\centering
\includegraphics[width=\textwidth]{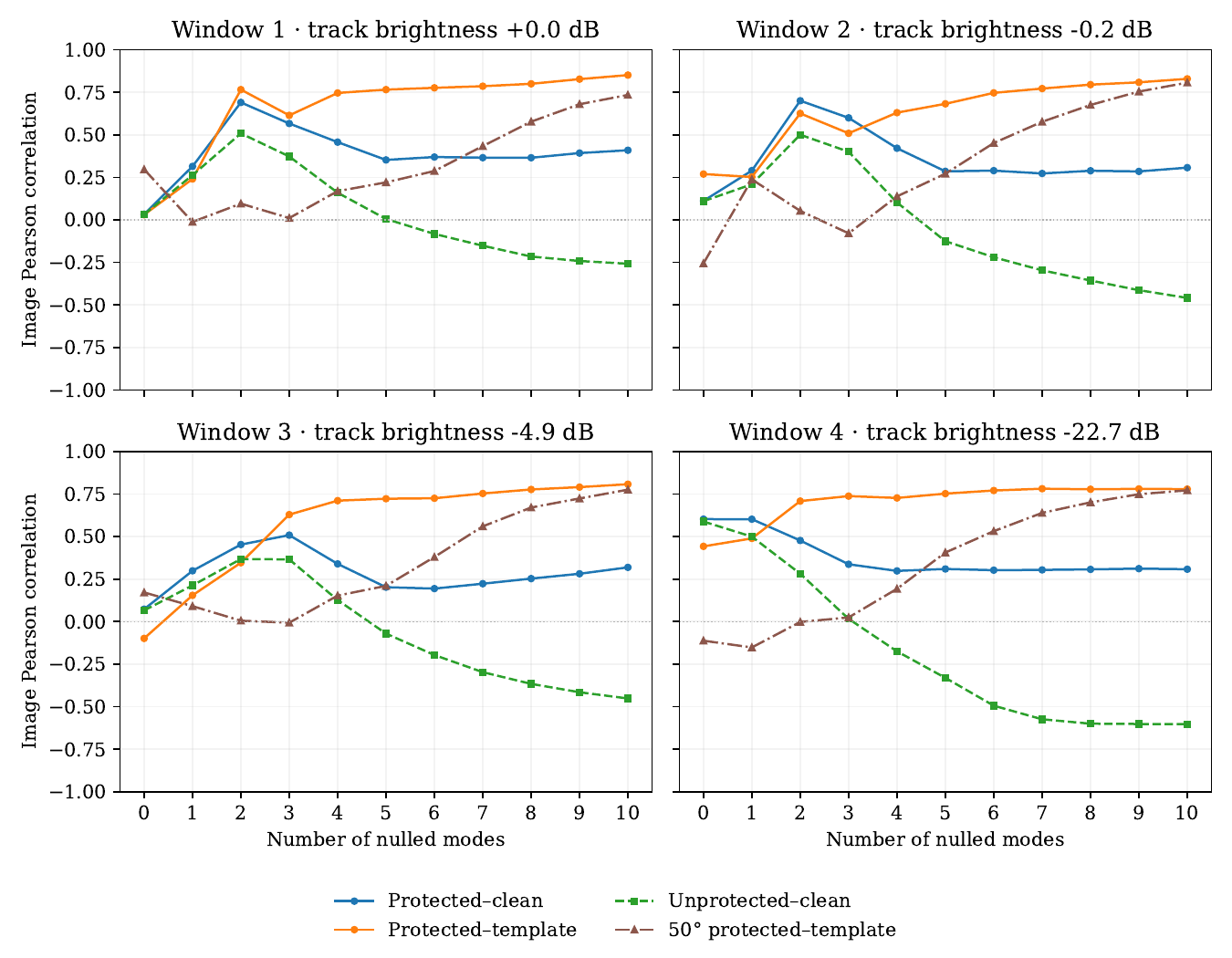}
\caption{Image-domain Pearson correlations for Windows 1--4 as a function of the number of eigenmodes nulled at each time step. Shown are the protected dirty image of the affected channel against the clean channel (protected--clean), the template image (protected--template), the unprotected data against the clean channel (unprotected--clean), and the protected dirty image using a falsified template rotated by $50^{\circ}$ against that same template ($50^{\circ}$ protected--template). The unprotected comparison retains Sun protection and shrinking but omits Galactic-emission protection. Panel annotations give the mean unmitigated track brightness relative to Window 1. Protection outperforms the unprotected comparison across the non-zero ranks shown. At high ranks, increasing correlation with both the true and falsified templates indicates a risk of injecting the assumed template into the result.}
\label{fig:rank-sweep}
\end{figure*}

\begin{figure}
\centering
\includegraphics[width=\columnwidth]{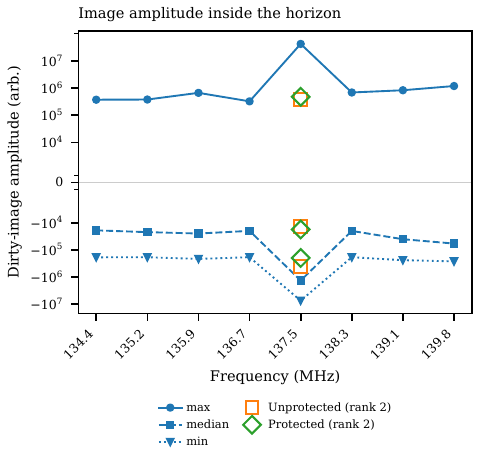}
\caption{Maximum, median, and minimum amplitudes of the dirty image from each channel in Window 2.
All products were formed after shrinking the Sun's eigenvalue contribution towards the noise floor. The open markers at the affected channel show the unprotected and protected mitigations, both with two eigenmodes nulled.
The raw data has a much higher maximum amplitude within the affected channel.
Both the protected and unprotected mitigations recover maximum and median amplitudes consistent with the other channels.
The minimum for the unprotected mitigation is slightly lower than that for the protected mitigation, likely due to over-subtraction of the Sun.}
\label{fig:channel-amplitudes}
\end{figure}

As this experiment is intended to demonstrate the viability of the proposed protection methods, we initially use a deliberately blunt approach and null a constant number of eigenmodes to test whether deep RFI filtering is possible while still retaining astronomical signal.
We repeat the experiment for $x=0$ to $x=10$ nulled eigenmodes, out of the 29 degrees of freedom available.
For illustration, the resulting images for Windows 1--4, assuming two eigenmodes nulled, are shown in Figure~\ref{fig:rfi-comparison}.
Two modes are chosen as this is the level at which unprotected nulling begins to show Galactic-plane structure in all four windows, and at which the correlations of the protected and unprotected mitigations with the clean channel are highest in Window 2.
The benefit of nulling two modes is consistent with averaging the XX and YY covariance matrices before filtering. Even if the satellite contribution is rank one in each polarisation, their average can have rank two when the effective spatial signatures are not perfectly collinear, for example because of imperfect calibration. In Window 4, as the satellite sets, a second nulled mode no longer improves the correlation.

In the raw data, the path and power of the satellite are clearly visible. The protected images show the expected astronomical morphology of the Galactic plane, with minimal artefacts along the satellite's path. 
They are also similar to both the template and the clean channel.
The satellite signal was suppressed by approximately 20~dB in the three windows where the satellite was wholly above the horizon.
The unprotected residuals still contain some astronomical structure; however, as we will see in the next section, it is clear that information has been lost.
To ensure a fair comparison, the unprotected mitigation applies the first-stage Sun protection and shrinking, and so the improvement here shows the impact of the second-stage model visibility subtraction only.
Using a completely unprotected mitigation would over-subtract the Sun in comparison to the clean channel image, biasing the correlation between the unprotected mitigation and the clean channel downwards.

\subsection{Robustness}\label{sec:orbcomm-robustness}
As a robustness check, we validated the protected data by comparing it to the clean channel and to the template.
We applied protected subspace projection to the affected channel and the Sun shrinking of step (e) to the clean channel.
For each number of eigenmodes nulled, image-domain Pearson correlations were calculated with the clean channel as well as with the template.
These correlations were also calculated for protected subspace projection using a template rotated by $50^{\circ}$, as well as for an unprotected mitigation.
These tests probe whether the
protection improves the correlation between the affected and clean data, and whether a falsified template can inject arbitrary structure, unsupported by the data, into the final images.
The results for all four windows are shown in Figure~\ref{fig:rank-sweep}. 

Two features stand out. The first is that the protected data strongly outperforms the unprotected data, particularly in the range of 2--4 nulled eigenmodes.
For example, in Window 2, at two nulled eigenmodes, the correlation with the clean channel is 0.700 for the protected data, as opposed to only 0.500 for the unprotected data, confirming that the protection mechanisms improve recovery of the underlying astronomical data.

The second feature is the regime beginning at 4--5 eigenmodes, in which both the protected and the $50^{\circ}$ falsified data become increasingly correlated with their respective templates.
This is unsurprising, as each nulled eigenmode should reduce the noise power in the image by roughly a fraction $1/N$, where $N$ is the number of retained antenna datastreams.
The template is then re-injected on top of a weaker noise foundation, allowing it to increasingly dominate the restored image.
This does suggest, however, that algorithms are required for nulled rank selection for protected subspace projection to avoid biasing the resulting images.

\begin{figure*}
\centering
\includegraphics[width=\textwidth]{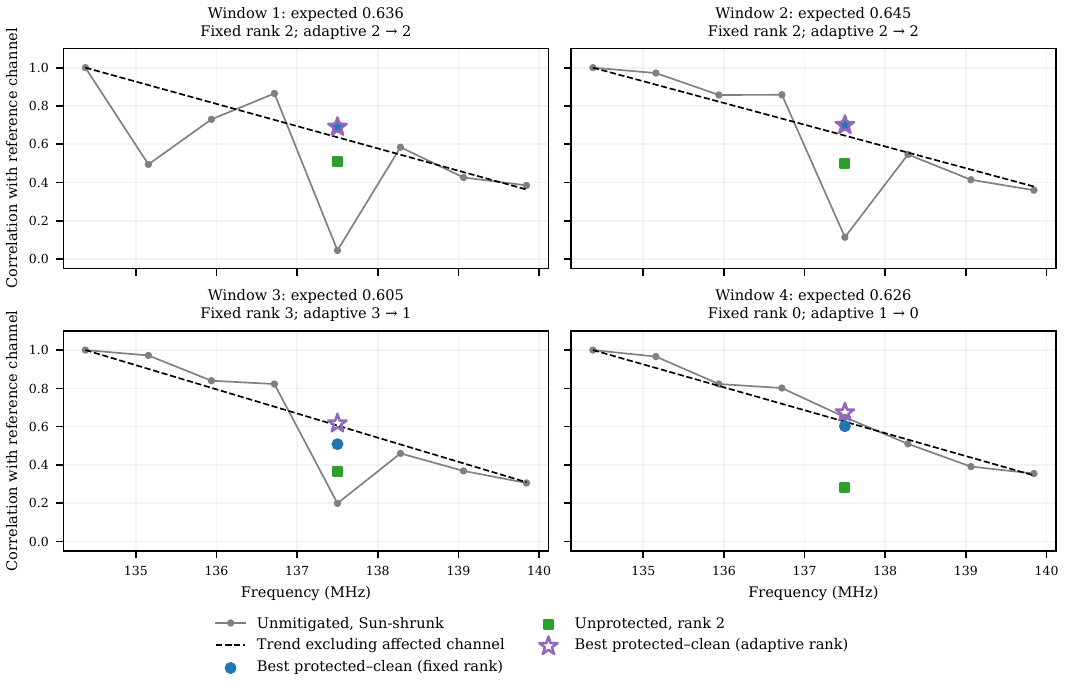}
\caption{Image correlation with the 134.375~MHz reference channel across the eight recorded channels, for each observing window. Grey curves show unmitigated images with Sun shrinking applied. Dashed lines show separate linear fits for each window, constrained to a correlation of one at the reference channel (channel zero, 134.375~MHz) and fitted with the affected channel at 137.5~MHz excluded. Blue circles show the highest protected--clean correlation among the tested fixed ranks, with the selected rank indicated above each panel. Green squares retain the two-mode comparison without Galactic-emission protection; Sun protection and shrinking remain applied. Purple stars show the adaptive-rank results, obtained by selecting the best rank from zero to ten independently in each 60-second half using the corresponding clean-channel reference image. The best ranks in the first and second 60-second halves are shown as ``adaptive $x \rightarrow y$'' above each panel. In Windows 1 and 2, both half-window choices match the best fixed rank for the full window, so the purple stars coincide with the blue circles.}
\label{fig:channel-rolloffs-four-windows}
\end{figure*}

As an independent validation, we compare the correlation for each window with the expected correlation between the clean channel and the affected channel in the absence of RFI, shown in Figure~\ref{fig:channel-rolloffs-four-windows}.
We constrain the linear fit to pass through unity correlation at the reference channel and exclude the affected channel. This gives expected correlations of 0.636, 0.645, 0.605 and 0.626 for Windows 1--4, respectively. 
Selecting the best fixed nulling rank from the tested range of zero to ten gives protected--clean correlations of 0.690, 0.700, 0.508 and 0.602, at ranks two, two, three, and zero, respectively.
The protected mitigation recovers a correlation consistent with the empirical inter-channel trend.
Moreover, Figure~\ref{fig:channel-amplitudes} shows that, in Window 2, the maximum and median image amplitudes after protected mitigation are consistent with those of the other channels.
Taken together, these results show that the protected mitigation is recovering both the morphology and the relative flux of the astronomical structures.

While the quality of the mitigated data exceeds expectations for the first two windows, the mitigation is imperfect in the last two windows, where the satellite apparent brightness is changing most rapidly. Given that the optimum number of nulled modes clearly varies within timescales as long as 120 seconds, variability within a window is a plausible reason why.
We therefore extended the analysis to treat the two halves of each window separately, thereby analysing eight 60-second intervals rather than four 120-second windows. 
In each interval we select the best protected rank independently. 
In Windows 1 and 2, both halves select two nulled modes, matching the best fixed rank for the full window and giving the same combined-image correlations. 
For Window 3, using three nulled modes in the first 60 seconds and one in the second gives a combined-image correlation of 0.616, close to the fitted expectation of 0.605 and improving on the 0.508 obtained with nulling a fixed rank in both halves.
In Window 4, nulling one mode in the first 60 seconds and zero modes in the second gives a combined-image correlation of 0.673, up from 0.602.

The fixed and half-window ranks were selected retrospectively using the corresponding clean-channel reference images. 
These comparisons illustrate the benefit of adaptively adjusting the nulling rank and the importance of extending this framework to include an automatic rank-selection method. 
The fixed-rank sweep in Figure~\ref{fig:rank-sweep} also shows that protection limits the loss of image correlation when unnecessary modes are nulled.

While this analysis shows that protected subspace projection can improve recovery of the sky, it also highlights the importance of using the most accurate available sky model and of nulling a reasonably correct number of eigenmodes.
That said, the template used was necessarily crude, as we scaled the sky map in frequency with a single assumed spectral index and adopted a model SKALA antenna primary beam.
This test shows that even a crude but reasonably correct model can improve recovery of the sky underlying the RFI.

\subsection{Computational Cost and Real-Time Implementation}
\label{sec:computational-cost}
In designing algorithms for use in real-time systems, it is important 
to consider the computational cost of the proposed methods. We now briefly
consider the cost of the protected subspace projection method.

Let $N$ be the number of antenna datastreams and $k$ the dimension of
the protected subspace. Constructing the complete unitary basis by QR decomposition of the $k$ vectors spanning the protected subspace has complexity $O(N^{2}k)$, using the Linear Algebra PACKage (LAPACK) routines \texttt{ZGEQRF} and \texttt{ZUNGQR} (\citealp{anderson_lapack_1999}; \citealp[Sections~3 and 9]{nag_zungqr}). The restricted covariance has dimensions
$(N-k)\times(N-k)$, and its dense eigendecomposition has computational cost
$O((N-k)^3)$. In the complete implemented
pipeline, PSD-limited template subtraction and solar eigenvalue shrinking also
require dense matrix decompositions. The overall mitigation cost therefore
remains $O(N^3)$ per channel and covariance update, with $O(N^2)$ working matrix
storage when integrations are processed sequentially.

Covariance formation, sky-model synthesis and imaging are separate costs.
At an update rate $f_{\mathrm{u}}$ over $N_{\mathrm{ch}}$ channels, the mitigation workload
scales as $O(N_{\mathrm{ch}} f_{\mathrm{u}} N^3)$ per unit time. 

\section{Conclusions and Future Work}

In this paper we have presented two methods for protecting astronomical signal from RFI mitigation algorithms: restricting the nulled subspace to the orthogonal complement of known spatial signatures for unresolved sources, and model-visibility subtraction and restoration for extended sources. Applied together to a LEO Orbcomm satellite pass, nulling two eigenmodes suppressed the satellite by approximately 20~dB while recovering images whose morphology matches the expected sky. In Window 2, with two eigenmodes nulled, the protected image had a correlation of 0.700 with the nearby clean-channel image, compared with 0.500 for unprotected filtering, confirming that the protection mechanisms materially improve recovery of the underlying astronomical signal.
This suggests that when applying these techniques, astronomers should model bright sources in the field and utilise the most appropriate algorithm for protecting them.

We have also demonstrated that the LAMBDA signal chain, from SKALA antennas through FPGA channelisation and the GPU correlation pipeline, can produce calibrated millisecond-cadence visibilities suitable for sophisticated spatial filtering on real astronomical and RFI signals.

These methods are not specific to LAMBDA and, with care, may be applied to other aperture arrays and to PAFs such as the cryoPAF at Murriyang. 
Higher frequencies and data rates are expected to increase the challenge.

A further extension is consistent mitigation across all polarisation products. Allowing the filters for the two orthogonal receptor polarisations to vary independently can alter their relative responses. Where the spatial signature of an interferer is the same in both polarisations, a common spatial projection can be applied consistently to the parallel-hand and cross-hand correlations. More generally, the eigendecomposition could be performed on the full $2N\times2N$ covariance matrix containing both receptor polarisations, allowing information from all correlation products to inform selection of the nulled subspace. Combined with protection of both polarisation responses of the astronomical source, this provides a route towards full-Stokes mitigation.

Several limitations remain. This work was conducted during the ongoing commissioning of the LAMBDA instrument, and while we have shown that the methods retain structure, their effects on
beam shape, system temperature, and imaging fidelity have not been characterised. 
Any correlated noise in the receiver system, due to factors like mutual coupling, also remains to be quantified and corrected for.
As LAMBDA matures and the full station is deployed, these effects, and the impact of RFI mitigation on widefield imaging more generally, can be quantified.
The methods also have a limited usable range: both the true and a deliberately falsified sky model become increasingly correlated with the output beyond four to five nulled eigenmodes on LAMBDA.
Aggressive nulling under this scheme therefore demands an accurate template, and the modest ranks used for our main result define the regime in which the output can be trusted.
This problem can be mitigated by integrating detection tests for the number of signals present, avoiding the nulling of too many eigenmodes.
Finally, more theoretical work is required to understand the statistical properties of these methods and to correct any statistical bias they introduce.

\section*{Data Availability}

Both the code and the calibration and observation data are available on Zenodo at \mbox{\url{https://zenodo.org/doi/10.5281/zenodo.22295566}} and \mbox{\url{https://zenodo.org/doi/10.5281/zenodo.22255363}}, respectively \citep{smallwood_lambda36_2026,smallwood_spatial-filtering-rfi-mitigation_2026}.

\section*{Acknowledgements}
We appreciate the comments of the anonymous reviewer that clarified and improved the argument of this paper.

Artificial Intelligence tools were used in the data analysis to automate the creation of charts,
the processing of data, and the extraction of insights: specifically, OpenAI Codex (with GPT 5.6-Sol)
and Claude Code (with Claude Fable 5, Opus 4.8, Opus 5, and Sonnet 4.5).
The period of use was June--August 2026. All code and outputs were verified by the lead author.

During manuscript revision in October 2026, OpenAI Codex (Astra) was used under author direction for additional data analysis, preparation of revised figures, consistency checks, and generation of small amounts of text that were reviewed and revised by the lead author.

Claude Code (with Claude Sonnet 4.5, Opus 4.5, and Fable 5) and OpenAI Codex (with GPT 5.4, 5.5, and 5.6-Sol)
were also used in the creation of the signal-processing pipeline for LAMBDA.
Code has been reviewed by the lead author and validated by an extensive test suite.

This work made use of \texttt{Python}, \texttt{numpy} \citep{harris_array_2020}, \texttt{matplotlib} \citep{hunter_matplotlib_2007}, \texttt{h5py}, \texttt{SciPy} \citep{virtanen_scipy_2020}, \texttt{pyuvdata} \citep{keating_pyuvdata_2025}, \texttt{healpy} \citep{zonca_healpy_2019}, \texttt{Gpredict}, \texttt{ska-ost-low-uv}\footnote{\url{https://gitlab.com/ska-telescope/ost/ska-ost-low-uv}}, and \texttt{Astropy} \citep{the_astropy_collaboration_astropy_2022}.

We acknowledge the Gomeroi people as the Traditional Owners of the land on which the Narrabri station of LAMBDA is situated.

We also acknowledge the work of all the engineers and scientists who have contributed to LAMBDA. 
A list will be provided in the upcoming system paper.
\section*{Financial Support}
The lead author is funded by the Commonwealth Scientific and Industrial Research Organisation (CSIRO) Industry PhD program, in partnership with Fourier Space Pty Ltd.

\section*{Conflicts of Interest}
None.

\bibliographystyle{paslike-fixed}

\bibliography{PhD}
\appendix

\section{Positive Semi-definiteness of Residual Visibilities}

Let $A,B\in\mathbb{C}^{n\times n}$ be Hermitian positive-definite matrices. We seek the largest value of $0\leq\alpha\leq 1$ such that
\begin{equation*}
	A-\alpha B \succeq 0,
\end{equation*}
where $\succeq 0$ denotes positive semi-definiteness.
Equivalently, we seek the largest fraction of $B$ that can be subtracted from $A$ while preserving positive semi-definiteness.
For this, we adapt the generalised-eigenvalue construction in Appendix~A.5.3 of \cite{boyd_convex_2004}.

\begin{lemma}
There exist a nonsingular matrix $V$ and a real diagonal matrix $\Lambda$ such that
	\begin{equation*}
		B = V\Lambda V^{*},
		\qquad
		A = VV^{*}.
	\end{equation*}
	The diagonal entries of $\Lambda$ are the generalised eigenvalues of the pair $(B,A)$.
\end{lemma}

\begin{proof}
	The result is given for real symmetric matrices in \citet[Appendix~A.5.3]{boyd_convex_2004}; the complex Hermitian case follows by replacing transposes with conjugate transposes.
	
	Since $A$ is Hermitian and positive definite, it has a unique Hermitian positive-definite square root $A^{1/2}$, and $A^{-1/2}$ exists. 
	
	Define
	\begin{equation*}
		C = A^{-1/2} B A^{-1/2}.
	\end{equation*}
	As $B$ and $A^{-1/2}$ are Hermitian,
	\begin{equation*}
		C^{*}
		=
		\left(A^{-1/2} B A^{-1/2}\right)^{*}
		=
		A^{-1/2} B A^{-1/2}
		=
		C,
	\end{equation*}
	so $C$ is Hermitian. By the spectral theorem, there exist a unitary matrix $U$ and a real diagonal matrix $\Lambda$ such that
	\begin{equation*}
		C = U\Lambda U^{*}.
	\end{equation*}
	Let
	\begin{equation*}
		V = A^{1/2}U.
	\end{equation*}
	Then
	\begin{equation*}
		VV^{*}
		=
		A^{1/2}UU^{*}A^{1/2}
		=
		A,
	\end{equation*}
	and
	\begin{align*}
		B
		&=
		A^{1/2}CA^{1/2}=
		V\Lambda V^{*}.
	\end{align*}
\end{proof}

Applying the lemma,
\begin{align*}
	A-\alpha B
	&=
	V\left(I-\alpha\Lambda\right)V^{*}.
\end{align*}

Congruence by a nonsingular matrix preserves positive semi-definiteness. To see this, take any $x\in\mathbb{C}^{n}$,
\begin{align*}
	x^{*}V\left(I-\alpha\Lambda\right)V^{*}x
	&=
	\left(V^{*}x\right)^{*}
	\left(I-\alpha\Lambda\right)
	\left(V^{*}x\right).
\end{align*}
Since $V$ is nonsingular, $V^{*}x$ ranges over all vectors in $\mathbb{C}^{n}$. Hence
\begin{equation*}
	A-\alpha B \succeq 0
	\quad\Longleftrightarrow\quad
	I-\alpha\Lambda \succeq 0.
\end{equation*}

Because $\Lambda$ is diagonal, this condition is equivalent to
\begin{equation*}
	1-\alpha\lambda_i \geq 0
	\qquad
	\text{for all }i,
\end{equation*}
where $\lambda_i$ are the generalised eigenvalues of the pair $(B,A)$. Since $A$ and $B$ are positive definite, all $\lambda_i$ are positive. The most restrictive condition corresponds to the largest generalised eigenvalue; thus, including the constraint $\alpha\leq 1$, the largest admissible value is
\begin{align*}
\alpha_{\max}
&= \min\left\{1,\frac{1}{\lambda_{\max}(B,A)}\right\} \\
&= \min\left\{1,\frac{1}{\lambda_{\max}\left(A^{-1/2}BA^{-1/2}\right)}\right\}.
\end{align*}

The last equality follows because the generalised eigenvalues of $(B,A)$ are the ordinary eigenvalues of $A^{-1/2}BA^{-1/2}$.

In the numerical implementation, very small eigenvalues of $A$ may cause the inverse square root $A^{-1/2}$ to become poorly conditioned. We therefore impose a small lower bound on the eigenvalues used to construct the inverse square root. When this floor is active, the calculation should be interpreted as using a regularised matrix
\begin{equation*}
	\widetilde{A}
	=
	U\operatorname{diag}
	\left(
	\max(\lambda_i,\epsilon)
	\right)U^{*}
\end{equation*}
in place of $A$. The resulting bound is then exact for $\widetilde{A}$, rather than for $A$ itself. For this reason, the residual matrix is checked numerically after subtraction to verify that it remains positive semi-definite. 

\end{document}